\documentclass{article}

\usepackage[hyperfootnotes=false]{hyperref}
\usepackage[preprint]{icml2027}
\usepackage{etoolbox}
\makeatletter
\patchcmd{\printAffiliationsAndNotice}{\ \\ \Notice@String}{}{}%
  {\PackageError{AGMin}{Unexpected ICML notice format}{}}
\makeatother
\usepackage{microtype}
\usepackage{graphicx}
\usepackage{booktabs}
\usepackage{multirow}
\usepackage{amsmath,amssymb,amsthm,mathtools}
\usepackage{algorithm}
\usepackage{algorithmic}
\usepackage{enumitem}
\theoremstyle{plain}
\newtheorem{theorem}{Theorem}
\newtheorem{corollary}{Corollary}
\newtheorem{proposition}{Proposition}

\theoremstyle{definition}

\theoremstyle{remark}

\newcommand{\E}{\mathbb{E}}
\newcommand{\Prob}{\mathbb{P}}
\newcommand{\ind}[1]{\mathbf{1}\!\left\{#1\right\}}

\newcommand{\AccMix}{\mathrm{Acc}_{\mathrm{mix}}}

\icmltitlerunning{Multimodal Strategic Classification Under Asymmetric Costs}

\begin{document}

\twocolumn[
\icmltitle{Multimodal Strategic Classification Under Asymmetric Costs}

\newcommand{\authorwithmail}[3]{%
  \href{mailto:#2}{\icmlauthor{#1}{#3}}}
\icmlsetsymbol{cor}{*}
\begin{icmlauthorlist}
  \hypersetup{urlcolor=black}
  \authorwithmail{Liyuan Zhang}{230269202@seu.edu.cn}{seu}
  \authorwithmail{Xiaolin Fang}{xiaolin@seu.edu.cn}{seu,cor}
  \authorwithmail{Tongxin Zhu}{zhutongxin@seu.edu.cn}{seu}
  \authorwithmail{Jinke Ma}{230260244@seu.edu.cn}{seu}
  \authorwithmail{Dongdong Gui}{dd.gui@seu.edu.cn}{seu}
  \authorwithmail{Teqi Wang}{wangteqi@seu.edu.cn}{seu}
\end{icmlauthorlist}
\icmlaffiliation{seu}{Southeast University, Nanjing, China}
\icmlcorrespondingauthor{\textsuperscript{*}Xiaolin Fang}{\href{mailto:xiaolin@seu.edu.cn}{xiaolin@seu.edu.cn}}

\hypersetup{pdfsubject={}}
\icmlkeywords{Strategic Classification, Multimodal Learning, Asymmetric Manipulation Costs, Minimax Duality, Robust Machine Learning}

\vskip 0.3in
]

\printAffiliationsAndNotice{}

\begin{abstract}
Modern screening and valuation systems, such as used-vehicle appraisal and rental pricing, combine modalities with severely asymmetric manipulation costs. Rewriting descriptions is nearly free, whereas falsifying verified platform histories or imagery remains prohibitively expensive.
In mixed populations of honest and strategic users, empirical risk minimization can leave classifiers vulnerable to manipulation. Strategically robust linear classifiers must increasingly downweight low-cost modalities, potentially sacrificing accuracy on honest users. Adversarially trained neural networks can also remain vulnerable when local gradient search misses distant, low-cost manipulations.
We prove that when low-cost modalities are freely manipulable and high-cost ones are immutable, the Bayes-optimal rule is an anchor-gated conjunction coupling an adaptive high-cost gate with a joint classifier.
To realize this structure under finite costs, we propose Anchor-Gated Minimum (AG-Min), a concave conjunction of two linear classifiers trained via an exact closed-form dual, and extend it to neural networks where the gate provably bounds the score attainable through manipulation.
Across seven datasets, linear AG-Min trained end to end and AG-Min-NL each outperform the best baseline in their class on 18 of 21 settings.
We further validate AG-Min with actual text manipulation via LLM-simulated strategic rewriting of fraudulent job postings.

\end{abstract}

\begin{figure}[t]
    \centering
    \includegraphics[width=\columnwidth]{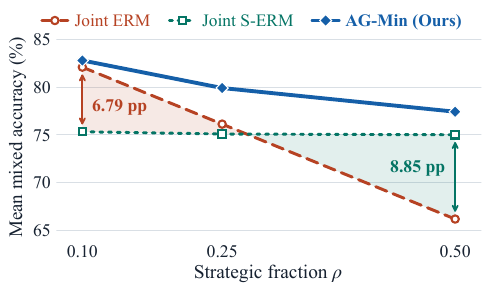}
    \caption{Mean mixed accuracy of linear models across seven datasets. Arrows indicate the gap between Joint ERM and Joint S-ERM in percentage points (pp).}
    \label{fig:regret_cliffs}
\end{figure}

\section{Introduction}
\label{sec:intro}
Automated decision systems increasingly evaluate user-submitted records that combine multiple data modalities \citep{baltruvsaitis2018multimodal, arazi2026multabench}. For example, online marketplaces appraising rentals or used \mbox{vehicles} combine descriptions and attributes provided by sellers with photographs and platform histories \citep{ye2018customized, huang2022dvm}. Whenever such decisions carry economic stakes, self-interested users adapt their inputs for favorable outcomes \citep{bruckner2012static, hardt2016strategic}.

Yet not all modalities are equally easy to manipulate. With large language models (LLMs), rewriting descriptions or inflating self-reported attributes takes seconds at negligible cost, whereas forging verified photographs or multi-year platform histories remains prohibitively expensive. We refer to this disparity as a \emph{cross-modal cost cliff}. We consider mixed populations in which strategic users can modify their inputs while honest users submit unaltered records \citep{shavit2020causal, jagadeesan2021alternative}.

Existing linear classifiers struggle in this setting. Standard empirical risk minimization (ERM) \citep{vapnik1991principles} ignores user adaptation and fails on strategic users.
Strategic ERM (S-ERM) accounts for user responses during training \citep{levanon2021strategic}. For linear rules, a known norm-based cost induces a uniform boundary shift when all users are strategic \citep{sundaram2021pac, rosenfeld2024one}.
However, we prove that as the manipulation cost of one modality approaches zero, any linear classifier that accepts some honest users and rejects some strategic users must assign vanishing normalized weight to that modality. This can hurt accuracy on honest users when the low-cost modality carries valuable predictive information.

Figure~\ref{fig:regret_cliffs} illustrates this trade-off for linear models. Joint ERM outperforms Joint S-ERM on average when $10\%$ of users behave strategically, but the ranking reverses when that fraction reaches $50\%$.

Nonlinear classifiers face a different challenge. Strategic responses can change their effective decision boundaries \citep{trachtenberg2025strategic}. Even with adversarial training \citep{goodfellow2015explaining, madry2018towards}, multi-layer perceptrons (MLPs) can remain vulnerable. Under the cross-modal cost cliff, the feasible manipulation region forms an elongated ellipsoid. A local search such as projected gradient descent (PGD) \citep{madry2018towards} can miss distant but inexpensive substitutions, such as copying the low-cost modality from a positive example. Under an attack that includes such substitutions, Joint S-ERM improves strategic accuracy over Joint ERM but still trails anchor-only screening (Section~\ref{sec:exp_nonlinear}).

In this paper, we ask: \emph{When manipulation costs drop toward zero on one modality while remaining high on another, what decision structure is optimal for a mixed population?}

In the limit where manipulating the low-cost modality becomes free, we prove that the Bayes-optimal rule over all measurable classifiers is an \textbf{anchor-gated conjunction} that treats the high-cost modality as an anchor, requiring each input to pass both an anchor gate and a joint classifier. The gate threshold adapts continuously to the fraction of strategic users, relaxing toward joint ERM when most are honest and tightening toward an anchor-only classifier as strategic behavior increases. Between these extremes, it outperforms anchor-only screening via two positive gain mechanisms, using the joint classifier to filter false positives with strong anchor evidence (Mechanism~I) and lowering the gate so the low-cost modality rescues borderline truthful positives (Mechanism~II). Both gains arise because honest users leave the low-cost modality unmanipulated, preserving predictive signal that the joint classifier can exploit behind the gate. Building on this characterization, we introduce \textbf{Anchor-Gated Minimum (AG-Min)} to extend anchor gating to finite manipulation costs, both as an exact concave two-plane classifier and as an architectural wrapper for deep networks. Our goal is to retain as much of the predictive value of the low-cost modality as possible while limiting the benefits of strategic manipulation. Our contributions are summarized as follows:

\begin{itemize}[leftmargin=*,align=left,topsep=2pt,itemsep=1pt,parsep=0pt, partopsep=0pt]
\item \textbf{Theory.} We prove that as the manipulation cost of one modality approaches zero, any normalized linear classifier making nonconstant predictions on both populations must assign vanishing weight to that modality (Theorem~\ref{thm:collapse1}). When manipulation is free and the anchor is immutable, the Bayes-optimal rule over all measurable classifiers is an anchor-gated conjunction (Theorem~\ref{thm:bayes}). We further characterize its two positive gain mechanisms over anchor-only screening, derive an upper bound on their achievable gain (Corollary~\ref{cor:dual_mech}).
\item \textbf{Method.} We introduce Anchor-Gated Minimum (AG-Min) to realize this conjunction under finite quadratic costs. A closed-form dual enables end-to-end training of the two-plane classifier without an inner optimization loop (Theorem~\ref{thm:dual}). For our neural extension (AG-Min-NL), a structural score bound (Proposition~\ref{prop:ceiling}) allows us to train against strategic manipulation without searching the vast perturbation space of the low-cost modality.
\item \textbf{Experiments.} Across seven benchmarks, linear AG-Min trained end to end and AG-Min-NL each outperform the best baseline in their class on 18 of 21 settings, with average gains of 1.68 and 1.17 percentage points, respectively. We also use an LLM to simulate realistic rewriting attacks on fraudulent job postings, showing that both models generalize beyond idealized feature-space manipulation.
\end{itemize}

\section{Related Work}
\label{sec:related}

\paragraph{Strategic Classification.}
Following work on static prediction games \citep{bruckner2012static}, \citet{hardt2016strategic} formulate strategic classification as a Stackelberg game in which users can modify their features at a cost to obtain favorable predictions.
Early studies examined online learning \citep{dong2018strategic, chen2020learning, ahmadi2021strategic}, social costs \citep{milli2019social}, information asymmetry \citep{ghalme2021strategic}, heterogeneous behavior \citep{jagadeesan2021alternative, sundaram2021pac}, causal improvement \citep{kleinberg2020classifiers, miller2020strategic, shavit2020causal, horowitz2023causal}, statistical learnability \citep{zhang2021incentive, sundaram2021pac}, and batch optimization \citep{levanon2021strategic, levanon2022generalized}.
An important line of research concerns how manipulation costs affect classification.
\citet{sundaram2021pac} observe that non-trivial linear classifiers must ignore zero-cost manipulation directions.
Subsequent studies consider unknown and personalized manipulation costs \citep{lechner2023strategic, shao2023strategic}.
\citet{rosenfeld2024one} show that even small errors in cost estimation can severely degrade accuracy under one-shot deployment, while \citet{alhanouti2026robust} further investigate decision-dependent cost uncertainty.
Strategic behavior also depends on the structure of the decision rule.
\citet{cohen2023sequential} compare the manipulation costs of passing multiple classifiers simultaneously or sequentially.
\citet{eilat2023strategic} study strategic classification with graph neural networks, while \citet{trachtenberg2025strategic} characterize how strategic behavior affects the expressive power of nonlinear classifiers.
More recently, \citet{geary2026nonlinear} use Lagrangian duality to approximate best responses and implicit differentiation to train nonlinear classifiers.
In this paper, we investigate how differences in manipulation costs across modalities shape the optimal decision rule for a mixed population.
We show that when one modality is freely manipulable and the other is immutable, an anchor-gated conjunction is Bayes-optimal among all measurable classifiers.

\paragraph{Adversarial Robustness and LLM Manipulation.}
Early work on adversarial machine learning examined test-time evasion \citep{biggio2013evasion}, adversarial training \citep{goodfellow2015explaining, madry2018towards}, and statistical learnability under adversarial perturbations \mbox{\citep{cullina2018pac}}.
\citet{sundaram2021pac} unify adversarial learning and strategic classification through user preferences.
\citet{ehrenberg2025adversaries} further incorporate uncertainty about adversarial incentives into robust training.
In multimodal settings, \citet{yang2021defending} propose a robust fusion strategy to detect and mitigate attacks on a single modality.
\citet{wang2024mmcert} and \citet{delattre2026certified} provide certified robustness guarantees through randomized subsampling and hybrid randomized smoothing, respectively.
The emergence of LLMs has also made textual manipulation increasingly accessible.
In hiring, \citet{cohen2025two} address strategic resume rewriting through a two-ticket scheme that evaluates both the submitted resume and an LLM-rewritten version.
In multimodal screening, AG-Min uses the harder-to-manipulate modality as a gate. If a submission fails this check, rewriting the text alone cannot secure acceptance.

\section{Problem Formulation}
\label{sec:prelim}

We consider binary classification over multimodal inputs $x = (x_1, x_2)$ and labels $y \in \{0, 1\}$, drawn jointly from an unknown distribution $\mathcal{D}$. Here, $x_1$ denotes low-cost, easily editable modalities (e.g., user edited text descriptions), while $x_2$ denotes high-cost, verified anchor modalities (e.g., verified images or platform history). A classifier $h(x) = \ind{g(x) \ge 0}$ makes binary predictions from a real-valued scoring function $g$, where $\ind{\cdot}$ is the indicator function.

\paragraph{Asymmetric Costs and User Best Response.}
Following standard strategic classification \citep{hardt2016strategic, rosenfeld2024one}, a strategic user seeks a positive prediction, receiving utility $u > 0$ if accepted and zero otherwise, and incurs a cost $c$ for perturbing $x$ to $x' = x + \delta$, where $\delta = (\delta_1, \delta_2)$ denotes the perturbation vector applied to the low-cost and high-cost modalities, respectively. To capture a cross-modal cost cliff, we use the asymmetric quadratic cost
\begin{equation}
    c(\delta_1, \delta_2) = \frac{c_1}{2}\|\delta_1\|_2^2 + \frac{c_2}{2}\|\delta_2\|_2^2, \qquad 0 < c_1 \ll c_2.
    \label{eq:cost}
\end{equation}
Given a deployed classifier $h$, a strategic user chooses a modified input $x^h$ to maximize net utility:
\begin{equation}
    x^h := \arg\max_{x' = x + \delta} \big[\, u\, h(x') - c(\delta_1, \delta_2) \,\big].
    \label{eq:br}
\end{equation}
Intuitively, a user remains at $x$ if already accepted or if reaching the positive region costs more than $u$, and otherwise moves to a feasible point $x'$ that achieves $h(x') = 1$. We focus on pure gaming, where modifying inputs does not alter the true label $y$.

\paragraph{Learning Objective in Mixed Populations.}
Following \citet{shavit2020causal}, we consider a mixed test population in which a fraction $\rho \in [0, 1]$ of users respond strategically, while the remaining $1 - \rho$ are honest and submit unaltered inputs $x$. The learner aims to choose a classifier $h$ that maximizes expected mixed accuracy:
\begin{equation}
    \max_{h} \; (1 - \rho)\,\Prob\big(h(x) = y\big) + \rho\,\Prob\big(h(x^h) = y\big),
    \label{eq:mixed_obj}
\end{equation}

In the fully strategic case ($\rho = 1$), shifting a linear classifier's intercept can offset known costs without losing accuracy \citep{rosenfeld2024one}. However, in a mixed population ($\rho \in (0, 1)$), any decision rule must balance accuracy on honest users against robustness to strategic users.

\paragraph{Scope.}
Our setting targets screening and valuation tasks with three properties: (i) a cross-modal cost cliff ($c_1 \ll c_2$), (ii) a mixed population of honest and strategic users ($\rho \in (0, 1)$), and (iii) pure gaming with complementary modalities, where $x_2$ alone provides a reliable baseline signal and $x_1$ provides additional predictive information beyond $x_2$. For example, in online recruitment fraud detection, editable job descriptions ($x_1$) accompany verified company metadata ($x_2$). Honest employers write truthfully, whereas fraudulent posters can rewrite $x_1$ with an LLM at negligible cost without making the job posting genuinely legitimate. Tasks where $x_2$ is uninformative or $x_1$ adds no signal beyond $x_2$ lie outside our scope.

\section{Optimal Classification Under Cost Cliff}
\label{sec:theory}
In this section, We formalize the trade-off between honest-user accuracy and strategic robustness that arises from the mixed objective \eqref{eq:mixed_obj} and the asymmetric cost \eqref{eq:cost}.

\subsection{The Linear Zero-Cost Collapse Dichotomy}

Consider a linear classifier $g(x) = w_1^\top x_1 + w_2^\top x_2 + b$ with weight vector $w = (w_1, w_2)$. By~\eqref{eq:cost} and~\eqref{eq:br}, a strategic user has budget $u$, so the maximum score they can achieve is
\begin{equation*}
    g^\star(x) := \sup_{c(\delta_1, \delta_2) \le u} g(x + \delta).
\end{equation*}
Because $g$ is linear and the cost~\eqref{eq:cost} is quadratic, this maximum reduces to a uniform shift independent of $x$:
\begin{align}
    g^\star(x) &= g(x) + \Delta(w), \nonumber \\
    \Delta(w) &:= \sqrt{2u\left(\frac{\|w_1\|_2^2}{c_1} + \frac{\|w_2\|_2^2}{c_2}\right)}.
    \label{eq:lin_shift}
\end{align}
Breaking ties in the user's favor, a strategic user is accepted if and only if $g^\star(x) \ge 0$. As $c_1 \to 0^+$, this uniform shift forces every linear rule into a sharp dichotomy.

\begin{theorem}[Linear Zero-Cost Collapse Dichotomy]
\label{thm:collapse1}
\samepage
Suppose $\|x\|_2 \le R$ almost surely for some finite $R>0$, with fixed utility $u>0$ and anchor cost $c_2>0$. Consider any linear classifier with $\|w\|_2=1$ that makes nonconstant predictions on honest users.
\begin{enumerate}
    \item \emph{(Strategic Breakdown.)} If $\Delta(w)>2R$, the classifier accepts every strategic user almost surely.
    \item \emph{(Low-Cost Modality Collapse.)} If the classifier also makes nonconstant predictions on strategic users, then
    \begin{equation}
        \|w_1\|_2 \le R\sqrt{\frac{2c_1}{u}}.
        \label{eq:collapse_rate}
    \end{equation}
    Consequently, as $c_1\to0^+$, the contribution of the low-cost modality to the score of any honest user vanishes uniformly at rate $\mathcal{O}(\sqrt{c_1})$.
\end{enumerate}
\end{theorem}

Geometrically, since $w^\top x$ spans a range of at most $2R$, a shift $\Delta(w)>2R$ makes every strategic user eligible for acceptance whenever some honest users are accepted. Linear classifiers thus face a fundamental dilemma. Retaining substantial weight on the low-cost modality leads to strategic breakdown, while avoiding this breakdown forces its contribution to honest-user scores to vanish.

\subsection{Bayes-Optimal Anchor-Gated Conjunction}

To characterize the nonlinear rule that overcomes Theorem~\ref{thm:collapse1}, we solve for the optimal measurable binary classifier in the idealized cost-cliff limit ($c_1 = 0$, $c_2 = \infty$), where strategic users can choose any $x_1'$ at zero cost while $x_2$ is immutable. Define the joint posterior, anchor-only posterior, and conditional joint Bayes accuracy as
\begin{align*}
    \eta_{\mathrm{joint}}(x) &:= \Prob(y = 1 \mid x), \\
    \eta_2(x_2) &:= \Prob(y = 1 \mid x_2), \\
    A_{\mathrm{joint}}^\star(x_2) &:= \E\big[\max\{\eta_{\mathrm{joint}}(x), 1 - \eta_{\mathrm{joint}}(x)\} \mid x_2\big].
\end{align*}
\begin{theorem}[Bayes-Optimal Anchor-Gated Conjunction]
\label{thm:bayes}
In the cost-cliff limit ($c_1 = 0$, $c_2 = \infty$), for any strategic fraction $\rho \in [0, 1)$, the Bayes-optimal classifier maximizing the mixed accuracy $\AccMix(h)$ in~\eqref{eq:mixed_obj} over all measurable binary functions is the anchor-gated conjunction
\begin{equation}
\begin{aligned}
    h^\star(x) &= \ind{\eta_2(x_2) \ge \tau^\star(x_2)}
                \wedge \ind{\eta_{\mathrm{joint}}(x) \ge \tfrac{1}{2}}
\end{aligned}
\label{eq:bayes_conj}
\end{equation}
with the $\rho$-adaptive anchor gate threshold
\begin{equation}
    \tau^\star(x_2) = \frac{1 - (1-\rho)A_{\mathrm{joint}}^\star(x_2)}{1 + \rho} \le \frac{1}{2}.
    \label{eq:tau_star}
\end{equation}
\end{theorem}
Since $x_2$ is immutable, we can optimize the decision rule separately for each anchor value. If any input is accepted at a given anchor, every strategic user with that anchor can gain acceptance by freely manipulating $x_1$. Comparing the mixed accuracy of rejecting all inputs with that of applying the joint Bayes rule at each anchor yields the threshold in~\eqref{eq:tau_star}.
At $\rho = 0$, \eqref{eq:bayes_conj} reduces to the joint Bayes rule. As the strategic fraction increases, the anchor threshold increases monotonically toward $1/2$. In the limit $\rho \to 1$, strategic users are accepted according to the anchor-only Bayes rule.

\subsection{Gain Decomposition and Class Imbalance}

Because the optimal threshold~\eqref{eq:tau_star} never exceeds $1/2$, comparing $h^\star$ against the optimal anchor-only rule reveals exactly where mixed-accuracy gains originate.

\begin{corollary}[Dual-Mechanism Gain and Ceiling]
\label{cor:dual_mech}
In the cost-cliff limit, let $h_2^\star(x_2) := \ind{\eta_2(x_2) \ge 1/2}$ be the anchor-only Bayes rule and $A_2^\star(x_2) := \max\{\eta_2(x_2), 1 - \eta_2(x_2)\}$ its conditional accuracy.
Suppressing $x_2$ inside expectations, the mixed-accuracy gain of $h^\star$ over $h_2^\star$ decomposes into two non-negative terms:
\begin{align}
    &\AccMix(h^\star) - \AccMix(h_2^\star) = G_{\mathrm{I}} + G_{\mathrm{II}}, \label{eq:dual_mech1} \\
    &G_{\mathrm{I}} := (1-\rho)\,\E\big[\ind{\eta_2 \ge 1/2}(A_{\mathrm{joint}}^\star - \eta_2)\big], \nonumber \\
    &G_{\mathrm{II}} := \E\big[\ind{\tau^\star \le \eta_2 < 1/2} \nonumber \\
    &\qquad \cdot \big((1-\rho)A_{\mathrm{joint}}^\star + (1+\rho)\eta_2 - 1\big)\big]. \nonumber
\end{align}
Moreover, the total gain satisfies the upper bound
\begin{equation}
\begin{aligned}
    0 &\le \AccMix(h^\star) - \AccMix(h_2^\star) \\
      &\le (1-\rho)\,\E\big[A_{\mathrm{joint}}^\star - A_2^\star\big].
\end{aligned}
\label{eq:oracle_bound2}
\end{equation}
\end{corollary}

Equation~\eqref{eq:dual_mech1} identifies two complementary mechanisms. In Region~I ($\eta_2 \geq 1/2$), joint information filters out false positives among honest users. In Region~II ($\tau^\star \leq \eta_2 < 1/2$), admitting borderline anchors improves honest-user accuracy enough to offset additional strategic errors. Meanwhile, the ceiling~\eqref{eq:oracle_bound2} formalizes the scope from Section~\ref{sec:prelim}: gains vanish unless some users are honest ($\rho < 1$) and $x_1$ adds predictive signal beyond $x_2$.

\begin{corollary}[Extension to Balanced Accuracy]
\label{cor:balanced}
Under class imbalance, let \emph{Balanced Mixed Accuracy} replace both accuracy terms in~\eqref{eq:mixed_obj} with balanced accuracy (the average of true positive and true negative rates). Reweighting $\mathcal{D}$ inversely by class priors yields a balanced distribution $\tilde{\mathcal{D}}$, equating Balanced Mixed Accuracy under $\mathcal{D}$ with standard mixed accuracy under $\tilde{\mathcal{D}}$. Because the strategic response $x^h$ does not depend on the label $y$, Theorems~\ref{thm:collapse1} and~\ref{thm:bayes} and Corollary~\ref{cor:dual_mech} hold verbatim under $\tilde{\mathcal{D}}$.
\end{corollary}

\section{Method}
\label{sec:method}

Theorem~\ref{thm:bayes} characterizes the Bayes-optimal decision rule in the idealized limit $(c_1 = 0, c_2 = \infty)$ as a binary conjunction of an anchor gate and a joint classifier. In this section, we translate this structure into tractable learning algorithms for arbitrary finite costs $(c_1, c_2)$.
We first instantiate this structure with two-plane linear classifiers, trained via an exact, loop-free dual, and then extend it to neural networks, where the anchor gate provably bounds the score attainable through manipulation.

\subsection{Two-Plane AG-Min and Exact Closed-Form Duality}
\label{sec:method_dual}

Observe that any conjunction of two threshold rules can be written as a single minimum score:
$\mathbf{1}\{g_a(x) \ge 0\} \wedge \mathbf{1}\{g_b(x) \ge 0\} = \mathbf{1}\{\min(g_a(x), g_b(x)) \ge 0\}$.
Guided by this identity, we parameterize \textbf{AG-Min} as the concave minimum of two linear branches:
\begin{equation}
    g(x; \theta) = \min\big(g_a(x),\, g_b(x)\big),
    \label{eq:agmin}
\end{equation}
where $g_a(x) = w_a^\top x + b_a$ is the \emph{anchor gate}, $g_b(x) = w_b^\top x + b_b$ is the \emph{joint branch}, and $\theta = (w_a, b_a, w_b, b_b)$ collects all parameters. Writing $x_1 \in \mathbb{R}^{d_1}$ and $x_2 \in \mathbb{R}^{d_2}$ with $d = d_1 + d_2$, we consider two linear variants: \textbf{Plug-in}, which fixes $w_{a,1} = 0$ and sets $(w_a, w_b)$ from pretrained anchor-only ERM and joint ERM models while tuning only $(b_a, b_b)$; and \textbf{End-to-End (E2E)}, which initializes $\theta$ from those branches and jointly optimizes all parameters. Setting $g_a \equiv g_b$ recovers a single hyperplane, so linear S-ERM is strictly nested inside AG-Min.

Geometrically, the acceptance region $\{x : g(x; \theta) \ge 0\}$ is the intersection of two halfspaces. While \citet{trachtenberg2025strategic} showed that strategic responses round the corners of polytope boundaries and complicate general nonlinear training, the concavity of~\eqref{eq:agmin} allows us to compute the exact best-response score $g^\star(x; \theta) := \sup_{c(\delta_1, \delta_2) \le u} g(x + \delta; \theta)$ in closed form.

For $\alpha \in [0, 1]$, let $w(\alpha) := \alpha w_a + (1 - \alpha) w_b$ and define the scalar dual objective
\begin{equation}
    \Phi(x, \alpha; \theta) := \alpha g_a(x) + (1 - \alpha) g_b(x) + \Delta\big(w(\alpha)\big),
    \label{eq:dual_phi}
\end{equation}
where $\Delta(\cdot)$ is the linear strategic shift in~\eqref{eq:lin_shift}.

\begin{theorem}[Exact Closed-Form Dual and Envelope Gradient]
\label{thm:dual}
For any input $x$ and budget $u > 0$, strong minimax duality holds with zero gap:
\begin{equation}
    g^\star(x; \theta) = \min_{\alpha \in [0, 1]} \Phi(x, \alpha; \theta).
    \label{eq:dual_obj}
\end{equation}
Moreover, $\Phi(x, \cdot; \theta)$ is convex on $[0, 1]$ and admits a closed-form minimizer $\alpha^\star(x)$. Whenever $w_a$ and $w_b$ are linearly independent, $\alpha^\star(x)$ is unique and $g^\star(x; \theta)$ is differentiable in $\theta$ with exact Danskin envelope gradient
\begin{equation}
    \nabla_\theta g^\star(x; \theta) = \nabla_\theta \Phi(x, \alpha; \theta)\big|_{\alpha = \alpha^\star(x)}.
    \label{eq:danskin}
\end{equation}
\end{theorem}

Rewriting $\min(g_a, g_b) = \min_{\alpha \in [0, 1]}(\alpha g_a + (1 - \alpha) g_b)$ lets Sion's minimax theorem \citep{sion1958general} swap the maximization and minimization, reducing the inner problem to a linear classifier with weight $w(\alpha)$ and shift $\Delta(w(\alpha))$. Because $\Delta(w(\alpha))^2$ is quadratic in $\alpha$ with input-independent coefficients, evaluating a batch of $n$ inputs takes only $O(n)$ scalar operations. When $w_a$ and $w_b$ are linearly independent, differentiating $\Phi$ with $\alpha^\star(x)$ held fixed yields the exact gradient without an inner optimization loop \citep{danskin1967theory}.

\subsection{Linear AG-Min Training}
\label{sec:method_train}

Given a training set $\mathcal{S}_{\mathrm{tr}} = \{(x_i, y_i)\}_{i=1}^n$, the \textbf{Plug-in} variant freezes the weights of separately fitted anchor-only ERM and joint ERM classifiers and tunes only $(b_a, b_b)$ on $\mathcal{S}_{\mathrm{tr}}$ to maximize $\mathrm{Acc}_{\mathrm{mix}}$ via Theorem~\ref{thm:dual}. To jointly optimize all parameters $\theta = (w_a, b_a, w_b, b_b)$, the \textbf{E2E} variant minimizes the mixed strategic logistic loss on $\mathcal{S}_{\mathrm{tr}}$:
\begin{align}
    \mathcal{L}_{\mathrm{mix}}(\theta) &= \frac{1}{n}\sum_{i=1}^n \omega_i \big[(1 - \rho)\ell(\tilde{y}_i g(x_i; \theta)) \nonumber \\
    &\quad + \rho\ell(\tilde{y}_i g^\star(x_i; \theta))\big],
    \label{eq:e2e_loss}
\end{align}
where $\tilde{y}_i = 2y_i - 1 \in \{-1, +1\}$, $\ell(z) = \log(1 + e^{-z})$, and $\omega_i$ equals $1$ on balanced tasks and the inverse class-prior weight from Corollary~\ref{cor:balanced} on imbalanced ones. Because Theorem~\ref{thm:dual} supplies exact best-response scores and gradients directly for the hard minimum, minimizing~\eqref{eq:e2e_loss} requires neither a smooth soft-min approximation (which underestimates scores near $g_a(x) = g_b(x)$) nor an inner best-response loop.

Algorithm~\ref{alg:agmin} summarizes the training procedures for both variants. Unlike Plug-in, E2E jointly updates all weights and biases via~\eqref{eq:e2e_loss}, adapting $g_a$ to open where $x_1$ adds the largest predictive gain while specializing $g_b$ on inputs that pass the gate.

\begin{algorithm}[t]
\caption{Training Linear AG-Min}
\label{alg:agmin}
\begin{algorithmic}[1]
\STATE \textbf{Input:} Training set $\mathcal{S}_{\mathrm{tr}}$, costs $(c_1, c_2)$, budget $u$, strategic fraction $\rho$, sample weights $\omega$, variant $\in \{\text{Plug-in}, \text{E2E}\}$.
\STATE Fit anchor-only ERM $g_{\mathrm{anc}}(x_2)$ (weights $w_{\mathrm{anc}}$) and joint ERM $g_{\mathrm{erm}}(x)$ (weights $w_{\mathrm{erm}}$) on $\mathcal{S}_{\mathrm{tr}}$.
\IF{variant is Plug-in}
    \STATE Fix $w_a \leftarrow (0, w_{\mathrm{anc}})$ and $w_b \leftarrow w_{\mathrm{erm}}$.
    \STATE Tune $(b_a, b_b)$ on $\mathcal{S}_{\mathrm{tr}}$ to maximize $\mathrm{Acc}_{\mathrm{mix}}$ using Theorem~\ref{thm:dual}.
\ELSIF{variant is E2E}
    \STATE Initialize $w_a \leftarrow (0, w_{\mathrm{anc}})$, $w_b \leftarrow w_{\mathrm{erm}}$, and $(b_a, b_b)$ from $(g_{\mathrm{anc}}, g_{\mathrm{erm}})$.
    \STATE Optimize $\theta = (w_a, b_a, w_b, b_b)$ on $\mathcal{S}_{\mathrm{tr}}$ by minimizing~\eqref{eq:e2e_loss} using Theorem~\ref{thm:dual}.
\ENDIF
\STATE \textbf{return} $g(\cdot; \theta) = \min(g_a(\cdot), g_b(\cdot))$.
\end{algorithmic}
\end{algorithm}

\subsection{Extension to Neural Networks}
\label{sec:method_nl}

Motivated by the Bayes-optimal structure in Theorem~\ref{thm:bayes}, we extend anchor gating to neural networks.

\smallskip
Unlike the linear case, nonlinear classifiers lack a closed-form dual over the elongated manipulation ellipsoid ($\sqrt{c_2 / c_1} \gg 1$). We therefore define \textbf{AG-Min-NL} by architecturally restricting the gate to $x_2$:
\begin{equation}
    g_{\mathrm{NL}}(x) = \min\big(f_a(x_2),\, f_b(x)\big),
    \label{eq:agmin_nl}
\end{equation}
where $f_a: \mathbb{R}^{d_2} \to \mathbb{R}$ and $f_b: \mathbb{R}^d \to \mathbb{R}$ are MLPs with joint parameters $\theta_{\mathrm{NL}}$.

\ifdim\dimexpr\pagegoal-\pagetotal\relax<5\baselineskip
  \newpage
\fi
\begin{proposition}[Structural Score Ceiling]
\label{prop:ceiling}
For any measurable $f_a$ and $f_b$, define
\begin{align*}
    g_{\mathrm{NL}}^\star(x) &:= \sup_{c(\delta_1, \delta_2) \le u} g_{\mathrm{NL}}(x + \delta), \\
    f_a^\star(x_2) &:= \sup_{(c_2 / 2)\|\delta_2\|_2^2 \le u} f_a(x_2 + \delta_2).
\end{align*}
Then for any $x_1$-only manipulation and any joint feasible perturbation, respectively,
\begin{align}
    \sup_{x'_1 \in \mathbb{R}^{d_1}} g_{\mathrm{NL}}(x'_1, x_2) &\le f_a(x_2), \nonumber \\
    g_{\mathrm{NL}}^\star(x) &\le f_a^\star(x_2).
    \label{eq:ceiling_joint}
\end{align}
Consequently, for any non-increasing margin loss $\ell$ and negative example ($\tilde{y} = -1$), $\ell(-g_{\mathrm{NL}}^\star(x)) \le \ell(-f_a^\star(x_2))$.
\end{proposition}

Proposition~\ref{prop:ceiling} provides an upper bound on the strategic loss for negative examples using only the anchor branch. This allows us to restrict adversarial search during training to the anchor modality, avoiding the vast perturbation space of the low-cost modality. We train AG-Min-NL end to end by minimizing
\begin{align}
    \mathcal{L}_{\mathrm{NL}}(\theta_{\mathrm{NL}}) &= \frac{1}{n}\sum_{i=1}^n \omega_i \Big[(1 - \rho)\ell\big(\tilde{y}_i g_{\mathrm{NL}}(x_i)\big) \nonumber \\
    &\quad + \rho\ell\big(\tilde{y}_i f_a^\star(x_{i,2})\big)\Big],
    \label{eq:nl_loss}
\end{align}
where $\tilde{y}_i, \ell, \omega_i$ are defined as in~\eqref{eq:e2e_loss}. We approximate $f_a^\star$ using PGD on the anchor modality. For positive examples, the strategic term serves as a surrogate whose tightness depends on whether the joint branch can attain the anchor score. The clean term trains both branches on unmodified inputs.

Users who fail the anchor gate cannot gain acceptance by manipulating the low-cost modality alone. Even under joint manipulation, AG-Min-NL cannot increase the false positive rate relative to using the same gate alone. Meanwhile, the joint branch can exploit complementary information from both modalities to distinguish honest users.

\section{Experiments}
\label{sec:experiments}
In this section, we evaluate AG-Min to answer four questions:

(\textbf{Q1})~How does linear AG-Min compare with single-hyperplane baselines as the strategic fraction varies?

(\textbf{Q2})~Does AG-Min remain competitive with Joint S-ERM as the manipulation cost gap between modalities narrows?

(\textbf{Q3})~How does AG-Min-NL compare with MLP baselines under strong attacks?

(\textbf{Q4})~Do these gains extend to real-world LLM-based text rewriting attacks?

\subsection{Experimental Setup}
\label{sec:exp_setup}

\paragraph{Datasets.}
We pair editable features with high-cost anchors across six multimodal datasets and one tabular dataset. For each of the five MulTaBench pricing tasks \citep{arazi2026multabench}, we label prices above the median as positive. \textbf{DVM-Car} \citep{huang2022dvm} pairs reported mileage and specifications with vehicle photos. \textbf{SoCal Houses} pairs floor area and bedroom counts with property photos. \textbf{S\~ao Paulo Houses} also uses photos as anchors, with property type and amenities as editable fields. \textbf{Airbnb NYC} pairs listing attributes with photos, host records, and review scores. \textbf{Painting Price} pairs style and dimensions with artwork images.

On \textbf{EMSCAD} \citep{vidros2017emscad}, we label legitimate job postings as positive and fraudulent ones (4.8\%) as negative. We pair editable text with structured metadata. On \textbf{Adult} \citep{becker1996adult,kohavi1996scaling}, we label annual incomes above \$50,000 as positive. Editable features include occupation and hours worked, while anchors include age and capital gains.

\begin{table*}[t]
\centering
\caption{Mixed accuracy (\%, mean $\pm$ SD over five seeds) for linear models under exact best responses. AG-Min (E2E) outperforms all five baselines in 18 of 21 settings.}
\label{tab:main_linear}
\small
\newcommand{\accSD}[1]{{\fontsize{7.5}{8.5}\selectfont\kern.55pt\textpm\kern.55pt#1}}
\setlength{\tabcolsep}{1.45pt}
\renewcommand{\arraystretch}{1.00}
\begin{tabular*}{\textwidth}{@{\extracolsep{\fill}}l c cc cc c cc c@{}}
\toprule
\multirow{2.35}{*}{Dataset} & \multirow{2.35}{*}{$\rho$} &
\multicolumn{2}{c}{\textbf{Joint}} & \multicolumn{2}{c}{\textbf{Anchor-only}} &
\multirow{2.35}{*}{\shortstack{Mixed\\S-Hinge}} & \multicolumn{2}{c}{\textbf{AG-Min}} & $\Delta_{\mathrm{E2E}}$ \\
\cmidrule(lr){3-4}\cmidrule(lr){5-6}\cmidrule(lr){8-9}
 & & ERM & S-ERM & ERM & S-ERM & & Plug-in & E2E & (pp) \\
\midrule
\multirow{3}{*}{DVM-Car} & 0.10 & \underline{90.97}\accSD{0.22} & 83.83\accSD{0.21} & 83.52\accSD{0.22} & 83.83\accSD{0.21} & 83.94\accSD{0.27} & 91.48\accSD{0.24} & \textbf{92.15}\accSD{0.19} & +1.18 \\
 & 0.25 & \underline{84.14}\accSD{0.18} & 83.53\accSD{0.26} & 82.60\accSD{0.19} & 83.54\accSD{0.26} & 83.67\accSD{0.21} & 87.42\accSD{0.25} & \textbf{88.95}\accSD{0.24} & +4.80 \\
 & 0.50 & 72.76\accSD{0.12} & 83.36\accSD{0.23} & 81.07\accSD{0.19} & 83.35\accSD{0.23} & \underline{83.52}\accSD{0.26} & 84.07\accSD{0.15} & \textbf{85.82}\accSD{0.31} & +2.30 \\
\addlinespace[1.6pt]
\multirow{3}{*}{EMSCAD$^\dagger$} & 0.10 & \underline{85.81}\accSD{1.93} & 81.32\accSD{1.92} & 79.42\accSD{1.45} & 81.26\accSD{1.87} & 81.83\accSD{2.16} & 86.04\accSD{1.95} & \textbf{87.87}\accSD{2.06} & +2.06 \\
 & 0.25 & 79.84\accSD{1.61} & 81.32\accSD{1.75} & 77.20\accSD{1.23} & 81.34\accSD{1.80} & \underline{81.62}\accSD{1.90} & 81.19\accSD{1.78} & \textbf{84.87}\accSD{1.25} & +3.24 \\
 & 0.50 & 69.90\accSD{1.07} & 81.56\accSD{1.57} & 73.51\accSD{1.14} & 81.53\accSD{1.56} & \underline{81.65}\accSD{1.77} & 82.88\accSD{0.74} & \textbf{84.65}\accSD{1.04} & +3.00 \\
\addlinespace[1.6pt]
\multirow{3}{*}{SoCal Houses} & 0.10 & \underline{82.60}\accSD{0.43} & 71.81\accSD{1.64} & 71.43\accSD{1.60} & 71.82\accSD{1.62} & 71.68\accSD{1.97} & \textbf{82.67}\accSD{0.43} & 82.63\accSD{0.51} & +0.03 \\
 & 0.25 & \underline{77.15}\accSD{0.36} & 71.69\accSD{1.75} & 70.90\accSD{1.46} & 71.67\accSD{1.75} & 71.43\accSD{1.72} & 78.03\accSD{0.41} & \textbf{79.15}\accSD{0.66} & +2.00 \\
 & 0.50 & 68.08\accSD{0.24} & 71.42\accSD{1.80} & 70.03\accSD{1.26} & 71.41\accSD{1.81} & \underline{71.46}\accSD{1.55} & 73.53\accSD{0.58} & \textbf{75.01}\accSD{0.78} & +3.55 \\
\addlinespace[1.6pt]
\multirow{3}{*}{S\~ao Paulo Houses} & 0.10 & \underline{86.00}\accSD{0.43} & 74.91\accSD{1.04} & 74.65\accSD{0.91} & 74.89\accSD{1.02} & 75.19\accSD{0.72} & 85.91\accSD{0.36} & \textbf{86.10}\accSD{0.40} & +0.10 \\
 & 0.25 & \underline{79.97}\accSD{0.36} & 74.68\accSD{1.11} & 74.06\accSD{0.90} & 74.69\accSD{1.10} & 74.97\accSD{1.00} & 81.07\accSD{0.45} & \textbf{82.01}\accSD{0.43} & +2.03 \\
 & 0.50 & 69.93\accSD{0.24} & 74.81\accSD{0.95} & 73.08\accSD{0.89} & 74.79\accSD{0.96} & \underline{74.96}\accSD{1.04} & 76.79\accSD{0.65} & \textbf{78.05}\accSD{0.56} & +3.08 \\
\addlinespace[1.6pt]
\multirow{3}{*}{Airbnb NYC} & 0.10 & \underline{80.44}\accSD{0.82} & 70.70\accSD{1.17} & 70.31\accSD{1.29} & 70.67\accSD{1.13} & 70.71\accSD{1.17} & \textbf{80.48}\accSD{0.96} & 78.99\accSD{0.89} & \textminus{}1.45 \\
 & 0.25 & \underline{75.30}\accSD{0.68} & 70.40\accSD{0.96} & 68.67\accSD{1.16} & 70.39\accSD{0.96} & 70.37\accSD{0.93} & 75.53\accSD{0.88} & \textbf{76.46}\accSD{0.37} & +1.16 \\
 & 0.50 & 66.74\accSD{0.45} & \underline{70.44}\accSD{1.06} & 65.93\accSD{0.96} & 70.41\accSD{1.07} & 70.38\accSD{1.06} & 69.14\accSD{0.87} & \textbf{73.24}\accSD{0.65} & +2.80 \\
\addlinespace[1.6pt]
\multirow{3}{*}{Painting Price} & 0.10 & \underline{70.09}\accSD{0.54} & 65.11\accSD{0.58} & 65.06\accSD{0.60} & 64.96\accSD{0.54} & 65.39\accSD{0.32} & 70.06\accSD{0.51} & \textbf{71.25}\accSD{0.56} & +1.16 \\
 & 0.25 & \underline{66.73}\accSD{0.45} & 64.82\accSD{0.45} & 64.66\accSD{0.58} & 64.75\accSD{0.39} & 65.00\accSD{0.66} & 67.42\accSD{0.66} & \textbf{68.81}\accSD{0.65} & +2.07 \\
 & 0.50 & 61.15\accSD{0.30} & 64.73\accSD{0.73} & 64.01\accSD{0.57} & 64.71\accSD{0.73} & \underline{64.93}\accSD{0.44} & 65.42\accSD{0.69} & \textbf{66.69}\accSD{0.68} & +1.76 \\
\addlinespace[1.6pt]
\multirow{3}{*}{Adult} & 0.10 & 78.91\accSD{0.31} & 79.62\accSD{0.21} & 79.00\accSD{0.33} & 79.61\accSD{0.22} & \underline{79.97}\accSD{0.43} & 80.16\accSD{0.20} & \textbf{80.76}\accSD{0.24} & +0.79 \\
 & 0.25 & 69.78\accSD{0.25} & 79.20\accSD{0.24} & 77.51\accSD{0.32} & 79.19\accSD{0.25} & \underline{79.29}\accSD{0.50} & \textbf{79.61}\accSD{0.21} & 79.23\accSD{0.40} & \textminus{}0.06 \\
 & 0.50 & 54.55\accSD{0.17} & 78.77\accSD{0.26} & 75.02\accSD{0.35} & 78.76\accSD{0.26} & \underline{79.03}\accSD{0.23} & \textbf{79.74}\accSD{0.27} & 78.58\accSD{0.29} & \textminus{}0.45 \\
\midrule
\multicolumn{2}{@{}l}{Mean accuracy (\%)} & 74.80 & 75.14 & 73.41 & 75.12 & 75.28 & 78.98 & \textbf{80.06} & +1.68 \\
\multicolumn{2}{@{}l}{Worst $\Delta$ (pp)} & \textminus{}24.48 & \textminus{}11.09 & \textminus{}11.34 & \textminus{}11.10 & \textminus{}10.92 & \textbf{\textminus{}1.30} & \textminus{}1.45 & \textemdash \\
\bottomrule
\end{tabular*}
\par\vspace{3pt}
\begin{minipage}{\textwidth}\small
\textit{Tables~\ref{tab:main_linear}--\ref{tab:nonlinear}.} $^\dagger$Balanced mixed accuracy. Bold marks the best mean. $\Delta$ is the gap to the best baseline (underlined) before rounding.
\end{minipage}
\end{table*}

\suppressfloats[t]
\begin{figure}[t]
    \centering
    \includegraphics[width=\columnwidth]{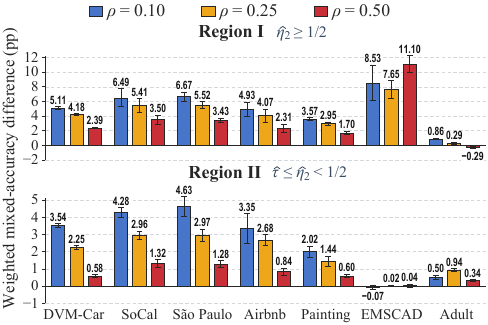}
    \caption{AG-Min (E2E) versus anchor-only screening in estimated Regions~I and~II (mean $\pm$ SD over five seeds). We use the metrics in Table~\ref{tab:main_linear}.}
    \label{fig:phase_transition}
\end{figure}

\paragraph{Baselines.}
We compare both linear AG-Min variants with five single-hyperplane baselines (Table~\ref{tab:main_linear}). \textbf{Joint ERM} fits logistic regression on both modalities. \textbf{Joint S-ERM} \citep{levanon2021strategic} minimizes a weighted sum of clean and strategic logistic losses. \textbf{Anchor-only ERM} fits logistic regression on the anchor alone. \textbf{Anchor-only S-ERM} applies the Joint S-ERM objective to the anchor alone. \textbf{Mixed S-Hinge} \citep[adapted from][]{rosenfeld2024one} combines the standard and cost-aware strategic hinge losses using the same weights as Joint S-ERM.

We compare \textbf{AG-Min-NL} with seven MLP baselines (Table~\ref{tab:nonlinear}). \textbf{Joint ERM} trains on clean inputs from both modalities. \textbf{Joint S-ERM} minimizes a weighted sum of clean and strategic losses, using cost-adjusted PGD to maximize acceptance scores. \textbf{Anchor-only ERM} trains on clean anchor features. \textbf{Anchor-only S-ERM} restricts strategic training to the anchor modality. \textbf{Joint PGD-AT} \citep{madry2018towards} uses PGD to maximize classification loss. \textbf{REGD-LD} and \textbf{TGD} \citep[adapted from][]{geary2026nonlinear} approximate minimum-cost strategic responses via Lagrangian duality. REGD-LD treats these responses as fixed during model updates, while TGD accounts for their dependence on model parameters through implicit differentiation.

\begin{table*}[t]
\centering
\caption{Mixed accuracy (\%, mean $\pm$ SD over three seeds) for neural networks under the combined attack. AG-Min-NL outperforms all seven baselines in 18 of 21 settings.}
\label{tab:nonlinear}
\small
\newcommand{\accSD}[1]{{\fontsize{7.5}{8.5}\selectfont\kern.55pt\textpm\kern.55pt#1}}
\setlength{\tabcolsep}{1.45pt}
\renewcommand{\arraystretch}{1.00}
\begin{tabular*}{\textwidth}{@{\extracolsep{\fill}}l c cc cc ccc c c@{}}
\toprule
\multirow{2.35}{*}{Dataset} & \multirow{2.35}{*}{$\rho$} &
\multicolumn{2}{c}{\textbf{Joint}} & \multicolumn{2}{c}{\textbf{Anchor-only}} &
\multicolumn{3}{c}{\textbf{Other joint baselines}} & \multirow{2.35}{*}{\textbf{AG-Min-NL}} & $\Delta_{\mathrm{NL}}$ \\
\cmidrule(lr){3-4}\cmidrule(lr){5-6}\cmidrule(lr){7-9}
 & & ERM & S-ERM & ERM & S-ERM & PGD-AT & REGD-LD & TGD & & (pp) \\
\midrule
\multirow{3}{*}{DVM-Car} & 0.10 & \underline{88.41}\accSD{0.18} & 87.39\accSD{0.59} & 86.00\accSD{0.23} & 85.97\accSD{0.09} & 74.90\accSD{0.93} & 87.76\accSD{0.11} & 88.00\accSD{0.12} & \textbf{90.92}\accSD{0.35} & +2.52 \\
 & 0.25 & 82.00\accSD{0.15} & 82.17\accSD{0.97} & 85.83\accSD{0.21} & \underline{85.89}\accSD{0.16} & 70.78\accSD{0.80} & 80.66\accSD{0.07} & 81.08\accSD{0.08} & \textbf{88.67}\accSD{0.20} & +2.78 \\
 & 0.50 & 71.33\accSD{0.10} & 77.99\accSD{1.18} & 85.53\accSD{0.18} & \underline{85.76}\accSD{0.21} & 63.90\accSD{0.59} & 69.64\accSD{0.06} & 70.27\accSD{0.11} & \textbf{87.06}\accSD{0.23} & +1.30 \\
\addlinespace[1.6pt]
\multirow{3}{*}{EMSCAD$^\dagger$} & 0.10 & 87.47\accSD{2.72} & 88.69\accSD{1.78} & 84.09\accSD{1.63} & 84.80\accSD{1.84} & 51.74\accSD{1.52} & \underline{\textbf{90.10}}\accSD{1.51} & 89.63\accSD{1.63} & 89.54\accSD{2.96} & \textminus{}0.55 \\
 & 0.25 & 81.22\accSD{2.27} & 81.95\accSD{1.43} & 83.63\accSD{1.61} & \underline{84.72}\accSD{2.53} & 51.45\accSD{1.26} & 82.87\accSD{0.22} & 83.29\accSD{1.14} & \textbf{89.17}\accSD{2.30} & +4.45 \\
 & 0.50 & 70.82\accSD{1.51} & 70.06\accSD{1.35} & 82.87\accSD{1.60} & \underline{84.65}\accSD{1.71} & 50.97\accSD{0.84} & 70.73\accSD{0.37} & 71.88\accSD{0.69} & \textbf{86.88}\accSD{1.93} & +2.23 \\
\addlinespace[1.6pt]
\multirow{3}{*}{SoCal Houses} & 0.10 & 85.15\accSD{0.58} & 82.48\accSD{1.29} & 77.03\accSD{2.02} & 76.74\accSD{2.10} & 59.69\accSD{4.88} & \underline{\textbf{85.32}}\accSD{0.96} & 85.09\accSD{0.70} & 84.67\accSD{0.47} & \textminus{}0.65 \\
 & 0.25 & \underline{79.28}\accSD{0.48} & 76.47\accSD{1.10} & 76.33\accSD{2.02} & 76.53\accSD{2.05} & 58.06\accSD{4.07} & 78.01\accSD{0.84} & 78.30\accSD{0.79} & \textbf{81.05}\accSD{0.72} & +1.76 \\
 & 0.50 & 69.50\accSD{0.32} & 68.40\accSD{1.29} & 75.18\accSD{2.03} & \underline{76.84}\accSD{1.75} & 55.35\accSD{2.71} & 66.59\accSD{0.36} & 67.42\accSD{0.32} & \textbf{78.66}\accSD{1.24} & +1.82 \\
\addlinespace[1.6pt]
\multirow{3}{*}{S\~ao Paulo Houses} & 0.10 & \underline{86.05}\accSD{0.11} & 84.55\accSD{0.52} & 79.16\accSD{0.64} & 78.95\accSD{0.85} & 61.85\accSD{4.97} & 85.81\accSD{0.24} & 85.88\accSD{0.08} & \textbf{86.32}\accSD{0.64} & +0.26 \\
 & 0.25 & \underline{80.02}\accSD{0.09} & 77.63\accSD{0.53} & 78.63\accSD{0.62} & 78.79\accSD{0.87} & 59.85\accSD{4.15} & 78.76\accSD{0.26} & 79.02\accSD{0.50} & \textbf{83.29}\accSD{0.25} & +3.27 \\
 & 0.50 & 69.96\accSD{0.06} & 70.71\accSD{1.75} & 77.75\accSD{0.61} & \underline{78.53}\accSD{0.67} & 56.52\accSD{2.76} & 67.75\accSD{0.29} & 68.43\accSD{0.31} & \textbf{80.84}\accSD{0.47} & +2.31 \\
\addlinespace[1.6pt]
\multirow{3}{*}{Airbnb NYC} & 0.10 & 79.16\accSD{0.89} & 79.13\accSD{0.38} & 71.00\accSD{0.96} & 71.56\accSD{1.37} & 67.10\accSD{0.72} & \underline{79.16}\accSD{0.86} & 79.02\accSD{0.45} & \textbf{79.62}\accSD{0.48} & +0.46 \\
 & 0.25 & 74.24\accSD{0.74} & \underline{75.92}\accSD{0.27} & 70.66\accSD{1.02} & 70.83\accSD{1.26} & 65.24\accSD{1.04} & 73.78\accSD{0.48} & 74.00\accSD{0.71} & \textbf{76.35}\accSD{0.66} & +0.43 \\
 & 0.50 & 66.03\accSD{0.50} & \underline{72.70}\accSD{0.58} & 70.09\accSD{1.15} & 70.75\accSD{0.78} & 62.15\accSD{1.61} & 65.38\accSD{0.60} & 65.55\accSD{0.29} & \textbf{73.35}\accSD{0.70} & +0.65 \\
\addlinespace[1.6pt]
\multirow{3}{*}{Painting Price} & 0.10 & \underline{\textbf{70.28}}\accSD{0.51} & 68.91\accSD{0.80} & 67.99\accSD{1.26} & 67.96\accSD{0.52} & 51.44\accSD{2.42} & 69.50\accSD{0.22} & 69.54\accSD{0.39} & 68.45\accSD{0.69} & \textminus{}1.83 \\
 & 0.25 & 66.90\accSD{0.42} & 66.16\accSD{0.69} & \underline{67.56}\accSD{1.26} & 66.89\accSD{0.65} & 51.20\accSD{2.02} & 65.44\accSD{0.25} & 65.55\accSD{0.08} & \textbf{67.98}\accSD{1.18} & +0.42 \\
 & 0.50 & 61.25\accSD{0.28} & 61.67\accSD{0.82} & 66.84\accSD{1.27} & \underline{67.24}\accSD{1.35} & 50.79\accSD{1.34} & 59.64\accSD{0.28} & 59.68\accSD{0.14} & \textbf{67.71}\accSD{0.92} & +0.47 \\
\addlinespace[1.6pt]
\multirow{3}{*}{Adult} & 0.10 & 78.52\accSD{0.58} & 78.30\accSD{1.88} & \underline{79.45}\accSD{0.15} & 79.45\accSD{0.16} & 65.14\accSD{4.95} & 78.28\accSD{0.21} & 78.35\accSD{0.39} & \textbf{81.37}\accSD{0.53} & +1.92 \\
 & 0.25 & 69.45\accSD{0.48} & 78.22\accSD{0.12} & 78.60\accSD{0.24} & \underline{78.79}\accSD{0.21} & 58.67\accSD{4.14} & 68.92\accSD{0.39} & 69.30\accSD{0.18} & \textbf{79.03}\accSD{0.42} & +0.24 \\
 & 0.50 & 54.33\accSD{0.32} & 77.04\accSD{0.70} & 77.16\accSD{0.43} & \underline{78.74}\accSD{1.14} & 47.88\accSD{2.78} & 53.61\accSD{0.28} & 54.06\accSD{0.36} & \textbf{79.01}\accSD{0.56} & +0.27 \\
\midrule
\multicolumn{2}{@{}l}{Mean accuracy (\%)} & 74.83 & 76.50 & 77.21 & 77.64 & 58.79 & 74.18 & 74.44 & \textbf{80.95} & +1.17 \\
\multicolumn{2}{@{}l}{Worst $\Delta$ (pp)} & \textminus{}24.41 & \textminus{}14.59 & \textminus{}8.30 & \textminus{}8.58 & \textminus{}38.36 & \textminus{}25.13 & \textminus{}24.68 & \textbf{\textminus{}1.83} & \textemdash \\
\bottomrule
\end{tabular*}
\end{table*}

\paragraph{Evaluation Protocol.}
For the main experiments (Tables~\ref{tab:main_linear} and~\ref{tab:nonlinear}), we set $c_1=10^{-4}$, $c_2=8$, and $u=1$, and vary the strategic fraction $\rho\in\{0.10,0.25,0.50\}$, yielding 21 settings across seven datasets. We report mixed accuracy, using balanced mixed accuracy on EMSCAD. We evaluate linear models using exact best responses. For all neural models, our combined attack applies cost-adjusted PGD to initially rejected inputs, both directly and after replacing the low-cost modality with that of a positive training example. We retain the highest score within budget. Implementation details are available in our code.

\suppressfloats[t]
\begin{figure}[t]
    \centering
    \includegraphics[width=\columnwidth]{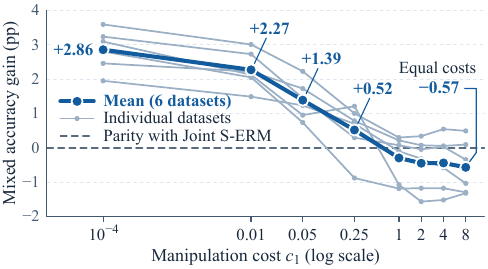}
    \caption{Mixed accuracy gain of AG-Min (E2E) over Joint~S-ERM on six datasets ($\rho=0.50$, $c_2=8$, five seeds).}
    \label{fig:cost_sweep}
\end{figure}

\subsection{Linear Performance Across Strategic Fractions (RQ1)}
\label{sec:exp_linear}

Table~\ref{tab:main_linear} shows that the strongest baseline shifts from Joint ERM to Mixed S-Hinge on most datasets as the strategic fraction increases. Joint S-ERM and Anchor-only S-ERM achieve nearly identical accuracy across all settings, consistent with the modality collapse predicted by Theorem~\ref{thm:collapse1}. \textbf{AG-Min (E2E)} outperforms the strongest baseline on six of seven datasets at each strategic fraction, with an average gain of $1.68$\,pp across all settings. \textbf{Plug-in} ranks first in the remaining three settings.

\paragraph{Mechanism Analysis.}
Figure~\ref{fig:phase_transition} compares AG-Min (E2E) with Anchor-only ERM in the two regions of Corollary~\ref{cor:dual_mech}, estimated using logistic regression. Both regions contribute positively across all five pricing tasks. The larger contribution comes from Region~I, where joint information can filter out false positives. In Region~II, joint information can recover borderline positives that anchor-only screening would reject, but the resulting gain diminishes as the strategic fraction increases.

\subsection{Robustness Across Manipulation Costs (RQ2)}
\label{sec:exp_cost}

Figure~\ref{fig:cost_sweep} shows that AG-Min (E2E) outperforms Joint S-ERM on all six datasets under the largest cost gap, with an average gain of $2.86$\,pp. As the manipulation cost gap narrows, both methods improve, but Joint S-ERM improves more rapidly, gradually closing the gap in performance. Even when manipulation costs are equal ($c_1=c_2=8$), AG-Min remains competitive, trailing Joint S-ERM by $0.57$\,pp on average.

\suppressfloats[t]
\begin{figure}[t]
    \centering
    \includegraphics[width=\columnwidth]{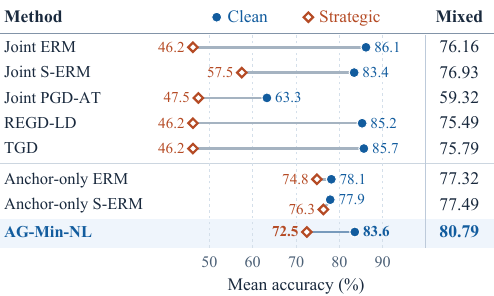}
    \caption{Mean accuracy across the seven datasets in Table~\ref{tab:nonlinear} at $\rho=0.25$. Mixed accuracy weights clean and strategic accuracy by 0.75 and 0.25.}
    \label{fig:mlp_balance}
\end{figure}

\subsection{Neural Network Performance Under Strong Attacks (RQ3)}
\label{sec:exp_nonlinear}

Table~\ref{tab:nonlinear} shows that \textbf{AG-Min-NL} outperforms the strongest MLP baseline in 18 of 21 settings, with an average gain of $1.17$\,pp. All three shortfalls occur at the lowest \mbox{strategic} fraction, where clean accuracy carries the most weight. At both higher fractions, AG-Min-NL leads on all seven datasets.

\paragraph{Clean and Strategic Accuracy.}
Figure~\ref{fig:mlp_balance} illustrates the trade-off at $\rho=0.25$. Joint S-ERM improves strategic accuracy over Joint ERM. AG-Min-NL improves it by a further $15.0$\,pp while maintaining nearly the same clean accuracy as Joint S-ERM. Compared with Anchor-only S-ERM, AG-Min-NL gains more in clean accuracy than it loses in strategic accuracy, yielding the highest mixed accuracy.

\subsection{Transfer to Real-World LLM Rewrite Attacks (RQ4)}
\label{sec:exp_llm}
\suppressfloats[t]

\begin{table}[t]
\centering
\caption{LLM rewrites on EMSCAD (\%, mean $\pm$ SD over five seeds). Best means in each block are bold.}
\label{tab:protocol_b}
\small
\newcommand{\accSD}[1]{{\fontsize{8}{9}\selectfont\,\textpm\,#1}}
\setlength{\tabcolsep}{1.4pt}
\begin{tabular*}{\columnwidth}{@{\extracolsep{\fill}}lccc@{}}
\toprule
Method & $\rho=0.10$ & $\rho=0.25$ & $\rho=0.50$ \\
\midrule
\textbf{Linear models} & \multicolumn{3}{c@{}}{Balanced mixed accuracy ($\uparrow$)} \\
\addlinespace[1.4pt]
Joint ERM & 88.48\accSD{2.10} & 86.51\accSD{2.05} & 83.23\accSD{1.98} \\
Anchor-only ERM & 80.89\accSD{1.63} & 80.89\accSD{1.63} & 80.89\accSD{1.63} \\
Joint S-ERM & 81.40\accSD{2.01} & 81.52\accSD{1.90} & 81.62\accSD{1.54} \\
AG-Min (Plug-in) & 88.59\accSD{2.20} & 87.07\accSD{2.22} & \textbf{85.35}\accSD{0.80} \\
AG-Min (E2E) & \textbf{89.00}\accSD{2.53} & \textbf{87.62}\accSD{2.38} & 85.13\accSD{2.18} \\
\midrule
\textbf{MLPs} & \multicolumn{3}{c@{}}{Balanced mixed accuracy ($\uparrow$)} \\
\addlinespace[1.4pt]
Joint ERM & 88.56\accSD{2.69} & 86.02\accSD{2.48} & 81.81\accSD{2.16} \\
AG-Min-NL & \textbf{90.19}\accSD{2.27} & \textbf{90.43}\accSD{1.99} & \textbf{89.16}\accSD{1.28} \\
\midrule
\textbf{MLPs} & \multicolumn{3}{c@{}}{Attack success rate ($\downarrow$)} \\
\addlinespace[1.4pt]
Joint ERM & 42.7\accSD{2.2} & 42.7\accSD{2.2} & 42.7\accSD{2.2} \\
AG-Min-NL & \textbf{14.4}\accSD{5.7} & \textbf{6.7}\accSD{2.9} & \textbf{4.8}\accSD{1.7} \\
\bottomrule
\end{tabular*}
\end{table}

To assess whether AG-Min generalizes beyond feature-space manipulation, we simulate LLM-based rewriting attacks on fraudulent job postings from EMSCAD. We use \texttt{Qwen2-VL-7B} to rewrite job titles, descriptions, and requirements while keeping the anchor metadata unchanged. We report balanced mixed accuracy and the attack success rate (ASR), defined as the fraction of initially rejected fraudulent postings that gain acceptance after rewriting.

Table~\ref{tab:protocol_b} shows that both linear AG-Min variants outperform all three linear baselines in balanced mixed accuracy at every strategic fraction. AG-Min-NL also consistently outperforms the Joint ERM MLP, with the advantage widening as the strategic fraction increases. At $\rho=0.50$, the two MLPs achieve nearly identical clean accuracy, but AG-Min-NL achieves substantially higher strategic accuracy. In particular, the ASR is only $4.8\%$ for AG-Min-NL, compared with $42.7\%$ for the Joint ERM MLP.

\section{Conclusion}
\label{sec:conclusion}

Even when strategic users can freely manipulate one modality, it can still provide valuable information for classifying honest users. We show that when the anchor modality is immutable, a Bayes-optimal decision rule requires each input to pass both an anchor gate and a joint classifier. The gate becomes stricter as the fraction of strategic users increases.

{\brokenpenalty=10000
We extend this structure to finite manipulation costs through \textbf{AG-Min} and its neural extension, \textbf{AG-Min-NL}. Across seven benchmarks, both methods outperform their strongest respective baselines in most settings. These gains also extend to real-world LLM-based rewriting attacks, demonstrating robustness beyond feature-space manipulation.\par}

Our analysis focuses on static binary classification under pure gaming. Future work could extend anchor gating to repeated interactions and settings where strategic actions can improve the underlying outcome.

\section*{Impact Statement}
This work advances machine learning in strategic environments where generative tools reduce the cost of manipulating digital self-reports. By anchoring decisions on harder-to-manipulate evidence, our methods can improve the robustness of automated screening and fraud-detection systems without penalizing honest users. However, if anchor features carry historical biases or if manipulation costs vary across demographic groups, anchor-gated classifiers could introduce disparate impacts; practitioners deploying such systems in high-stakes domains should audit anchor fairness and monitor subgroup error rates before deployment.


\begin{thebibliography}{43}
\providecommand{\natexlab}[1]{#1}
\providecommand{\url}[1]{\texttt{#1}}
\expandafter\ifx\csname urlstyle\endcsname\relax
  \providecommand{\doi}[1]{doi: #1}\else
  \providecommand{\doi}{doi: \begingroup \urlstyle{rm}\Url}\fi

\bibitem[Ahmadi et~al.(2021)Ahmadi, Beyhaghi, Blum, and
  Naggita]{ahmadi2021strategic}
Ahmadi, S., Beyhaghi, H., Blum, A., and Naggita, K.
\newblock The strategic perceptron.
\newblock In \emph{\href{https://arxiv.org/abs/2008.01710}{Proceedings of the
  22nd ACM Conference on Economics and Computation (EC)}}, pp.\  6--25, 2021.
\newblock \doi{10.1145/3465456.3467629}.

\bibitem[Alhanouti et~al.(2026)Alhanouti, Bayraksan, and
  Naghizadeh]{alhanouti2026robust}
Alhanouti, S., Bayraksan, G., and Naghizadeh, P.
\newblock Robust strategic classification under decision-dependent cost
  uncertainty.
\newblock In
  \emph{\href{https://proceedings.mlr.press/v306/alhanouti26a.html}{International
  Conference on Machine Learning}}, volume 306, pp.\  1880--1908. PMLR, 2026.

\bibitem[Arazi et~al.(2026)Arazi, Shapira, Grunblat, Ventura, Hoffer, Blayer,
  Holzm{\"u}ller, Purucker, Varoquaux, Hutter, and
  Reichart]{arazi2026multabench}
Arazi, A., Shapira, E., Grunblat, S., Ventura, M., Hoffer, E., Blayer, G.,
  Holzm{\"u}ller, D., Purucker, L., Varoquaux, G., Hutter, F., and Reichart, R.
\newblock {MulTaBench}: Benchmarking multimodal tabular learning with text and
  image.
\newblock \emph{\href{https://arxiv.org/abs/2605.10616}{arXiv preprint
  arXiv:2605.10616}}, 2026.
\newblock Accepted to {NeurIPS} 2026.

\bibitem[Baltru{\v{s}}aitis et~al.(2019)Baltru{\v{s}}aitis, Ahuja, and
  Morency]{baltruvsaitis2018multimodal}
Baltru{\v{s}}aitis, T., Ahuja, C., and Morency, L.-P.
\newblock Multimodal machine learning: A survey and taxonomy.
\newblock \emph{\href{https://arxiv.org/abs/1705.09406}{IEEE Transactions on
  Pattern Analysis and Machine Intelligence}}, 41\penalty0 (2):\penalty0
  423--443, 2019.
\newblock \doi{10.1109/tpami.2018.2798607}.

\bibitem[Becker \& Kohavi(1996)Becker and Kohavi]{becker1996adult}
Becker, B. and Kohavi, R.
\newblock Adult.
\newblock \href{https://archive.ics.uci.edu/dataset/2/adult}{{UCI} Machine
  Learning Repository}, 1996.

\bibitem[Biggio et~al.(2013)Biggio, Corona, Maiorca, Nelson, {\v{S}}rndi{\'c},
  Laskov, Giacinto, and Roli]{biggio2013evasion}
Biggio, B., Corona, I., Maiorca, D., Nelson, B., {\v{S}}rndi{\'c}, N., Laskov,
  P., Giacinto, G., and Roli, F.
\newblock Evasion attacks against machine learning at test time.
\newblock In \emph{\href{https://doi.org/10.1007/978-3-642-40994-3_25}{Joint
  European Conference on Machine Learning and Knowledge Discovery in Databases
  (ECML PKDD)}}, pp.\  387--402, 2013.
\newblock \doi{10.1007/978-3-642-40994-3_25}.

\bibitem[Br{\"u}ckner et~al.(2012)Br{\"u}ckner, Kanzow, and
  Scheffer]{bruckner2012static}
Br{\"u}ckner, M., Kanzow, C., and Scheffer, T.
\newblock Static prediction games for adversarial learning problems.
\newblock \emph{\href{https://jmlr.org/papers/v13/brueckner12a.html}{Journal of
  Machine Learning Research}}, 13\penalty0 (85):\penalty0 2617--2654, 2012.

\bibitem[Chen et~al.(2020)Chen, Liu, and Podimata]{chen2020learning}
Chen, Y., Liu, Y., and Podimata, C.
\newblock Learning strategy-aware linear classifiers.
\newblock In
  \emph{\href{https://proceedings.neurips.cc/paper_files/paper/2020/hash/ae87a54e183c075c494c4d397d126a66-Abstract.html}{Advances
  in Neural Information Processing Systems (NeurIPS)}}, volume~33, pp.\
  15265--15276, 2020.

\bibitem[Cohen et~al.(2023)Cohen, Sharifi-Malvajerdi, Stangl, Vakilian, and
  Ziani]{cohen2023sequential}
Cohen, L., Sharifi-Malvajerdi, S., Stangl, K., Vakilian, A., and Ziani, J.
\newblock Sequential strategic screening.
\newblock In
  \emph{\href{https://proceedings.mlr.press/v202/cohen23a.html}{International
  Conference on Machine Learning}}, volume 202, pp.\  6279--6295. PMLR, 2023.

\bibitem[Cohen et~al.(2025)Cohen, Hong, Hsieh, and Shen]{cohen2025two}
Cohen, L., Hong, C., Hsieh, J., and Shen, J.~H.
\newblock Two tickets are better than one: Fair and accurate hiring under
  strategic {LLM} manipulations.
\newblock In
  \emph{\href{https://proceedings.mlr.press/v267/cohen25a.html}{International
  Conference on Machine Learning}}, volume 267, pp.\  11142--11172. PMLR, 2025.

\bibitem[Cullina et~al.(2018)Cullina, Bhagoji, and Mittal]{cullina2018pac}
Cullina, D., Bhagoji, A.~N., and Mittal, P.
\newblock {PAC}-learning in the presence of adversaries.
\newblock In
  \emph{\href{https://proceedings.neurips.cc/paper/2018/hash/8f85517967795eeef66c225f7883bdcb-Abstract.html}{Advances
  in Neural Information Processing Systems (NeurIPS)}}, volume~31, pp.\
  230--241, 2018.

\bibitem[Danskin(1967)]{danskin1967theory}
Danskin, J.~M.
\newblock \emph{The Theory of Max-Min and its Application to Weapons Allocation
  Problems}.
\newblock \href{https://doi.org/10.1007/978-3-642-46092-0}{Springer-Verlag},
  1967.
\newblock \doi{10.1007/978-3-642-46092-0}.

\bibitem[Delattre et~al.(2026)Delattre, Wu, Caillon, Lim, and
  Cao]{delattre2026certified}
Delattre, B., Wu, H., Caillon, P., Lim, W. Y.~B., and Cao, Y.
\newblock Certified robustness under heterogeneous perturbations via hybrid
  randomized smoothing.
\newblock In
  \emph{\href{https://proceedings.mlr.press/v306/delattre26a.html}{International
  Conference on Machine Learning}}, volume 306, pp.\  23613--23636. PMLR, 2026.

\bibitem[Dong et~al.(2018)Dong, Roth, Schutzman, Waggoner, and
  Wu]{dong2018strategic}
Dong, J., Roth, A., Schutzman, Z., Waggoner, B., and Wu, Z.~S.
\newblock Strategic classification from revealed preferences.
\newblock In \emph{\href{https://arxiv.org/abs/1710.07887}{Proceedings of the
  2018 ACM Conference on Economics and Computation (EC)}}, pp.\  55--70, 2018.
\newblock \doi{10.1145/3219166.3219193}.

\bibitem[Ehrenberg et~al.(2025)Ehrenberg, Ganz, and
  Rosenfeld]{ehrenberg2025adversaries}
Ehrenberg, M., Ganz, R., and Rosenfeld, N.
\newblock Adversaries with incentives: A strategic alternative to adversarial
  robustness.
\newblock In
  \emph{\href{https://proceedings.iclr.cc/paper_files/paper/2025/hash/d079de28c5e3f22e3507db24e870126b-Abstract-Conference.html}{International
  Conference on Learning Representations (ICLR)}}, 2025.

\bibitem[Eilat et~al.(2023)Eilat, Finkelshtein, Baskin, and
  Rosenfeld]{eilat2023strategic}
Eilat, I., Finkelshtein, B., Baskin, C., and Rosenfeld, N.
\newblock Strategic classification with graph neural networks.
\newblock In \emph{\href{https://arxiv.org/abs/2205.15765}{International
  Conference on Learning Representations (ICLR)}}, 2023.

\bibitem[Geary et~al.(2026)Geary, Gao, and Gouk]{geary2026nonlinear}
Geary, J., Gao, B., and Gouk, H.
\newblock Non-linear strategic classification made practical.
\newblock \emph{\href{https://arxiv.org/abs/2606.28204}{arXiv preprint
  arXiv:2606.28204}}, 2026.

\bibitem[Ghalme et~al.(2021)Ghalme, Nair, Eilat, Talgam-Cohen, and
  Rosenfeld]{ghalme2021strategic}
Ghalme, G., Nair, V., Eilat, I., Talgam-Cohen, I., and Rosenfeld, N.
\newblock Strategic classification in the dark.
\newblock In
  \emph{\href{https://proceedings.mlr.press/v139/ghalme21a.html}{International
  Conference on Machine Learning}}, volume 139, pp.\  3672--3681. PMLR, 2021.

\bibitem[Goodfellow et~al.(2015)Goodfellow, Shlens, and
  Szegedy]{goodfellow2015explaining}
Goodfellow, I.~J., Shlens, J., and Szegedy, C.
\newblock Explaining and harnessing adversarial examples.
\newblock In \emph{\href{https://arxiv.org/abs/1412.6572}{International
  Conference on Learning Representations}}, 2015.

\bibitem[Hardt et~al.(2016)Hardt, Megiddo, Papadimitriou, and
  Wootters]{hardt2016strategic}
Hardt, M., Megiddo, N., Papadimitriou, C., and Wootters, M.
\newblock Strategic classification.
\newblock In \emph{\href{https://arxiv.org/abs/1506.06980}{Proceedings of the
  2016 ACM Conference on Innovations in Theoretical Computer Science (ITCS)}},
  pp.\  111--122, 2016.
\newblock \doi{10.1145/2840728.2840730}.

\bibitem[Horowitz \& Rosenfeld(2023)Horowitz and Rosenfeld]{horowitz2023causal}
Horowitz, G. and Rosenfeld, N.
\newblock Causal strategic classification: A tale of two shifts.
\newblock In
  \emph{\href{https://proceedings.mlr.press/v202/horowitz23a.html}{International
  Conference on Machine Learning}}, volume 202, pp.\  13233--13253. PMLR, 2023.

\bibitem[Huang et~al.(2022)Huang, Chen, Luo, Yue, and Ounis]{huang2022dvm}
Huang, J., Chen, B., Luo, L., Yue, S., and Ounis, I.
\newblock {DVM-CAR}: A large-scale automotive dataset for visual marketing
  research and applications.
\newblock In \emph{\href{https://arxiv.org/abs/2109.00881}{2022 IEEE
  International Conference on Big Data (Big Data)}}, pp.\  4140--4147. IEEE,
  2022.
\newblock \doi{10.1109/bigdata55660.2022.10020634}.

\bibitem[Jagadeesan et~al.(2021)Jagadeesan, Mendler-D{\"u}nner, and
  Hardt]{jagadeesan2021alternative}
Jagadeesan, M., Mendler-D{\"u}nner, C., and Hardt, M.
\newblock Alternative microfoundations for strategic classification.
\newblock In
  \emph{\href{https://proceedings.mlr.press/v139/jagadeesan21a.html}{International
  Conference on Machine Learning}}, volume 139, pp.\  4687--4697. PMLR, 2021.

\bibitem[Kleinberg \& Raghavan(2020)Kleinberg and
  Raghavan]{kleinberg2020classifiers}
Kleinberg, J. and Raghavan, M.
\newblock How do classifiers induce agents to invest effort strategically?
\newblock \emph{\href{https://arxiv.org/abs/1807.05307}{ACM Transactions on
  Economics and Computation (TEAC)}}, 8\penalty0 (4):\penalty0 1--23, 2020.
\newblock \doi{10.1145/3417742}.

\bibitem[Kohavi(1996)]{kohavi1996scaling}
Kohavi, R.
\newblock Scaling up the accuracy of {Naive-Bayes} classifiers: A decision-tree
  hybrid.
\newblock In
  \emph{\href{https://cdn.aaai.org/KDD/1996/KDD96-033.pdf}{Proceedings of the
  Second International Conference on Knowledge Discovery and Data Mining
  (KDD)}}, pp.\  202--207, 1996.

\bibitem[Lechner et~al.(2023)Lechner, Urner, and
  Ben-David]{lechner2023strategic}
Lechner, T., Urner, R., and Ben-David, S.
\newblock Strategic classification with unknown user manipulations.
\newblock In
  \emph{\href{https://proceedings.mlr.press/v202/lechner23a.html}{International
  Conference on Machine Learning}}, volume 202, pp.\  18714--18732. PMLR, 2023.

\bibitem[Levanon \& Rosenfeld(2021)Levanon and Rosenfeld]{levanon2021strategic}
Levanon, S. and Rosenfeld, N.
\newblock Strategic classification made practical.
\newblock In
  \emph{\href{https://proceedings.mlr.press/v139/levanon21a.html}{International
  Conference on Machine Learning}}, volume 139, pp.\  6243--6253. PMLR, 2021.

\bibitem[Levanon \& Rosenfeld(2022)Levanon and
  Rosenfeld]{levanon2022generalized}
Levanon, S. and Rosenfeld, N.
\newblock Generalized strategic classification and the case of aligned
  incentives.
\newblock In
  \emph{\href{https://proceedings.mlr.press/v162/levanon22a.html}{International
  Conference on Machine Learning}}, volume 162, pp.\  12593--12618. PMLR, 2022.

\bibitem[Madry et~al.(2018)Madry, Makelov, Schmidt, Tsipras, and
  Vladu]{madry2018towards}
Madry, A., Makelov, A., Schmidt, L., Tsipras, D., and Vladu, A.
\newblock Towards deep learning models resistant to adversarial attacks.
\newblock In \emph{\href{https://arxiv.org/abs/1706.06083}{International
  Conference on Learning Representations (ICLR)}}, 2018.

\bibitem[Miller et~al.(2020)Miller, Milli, and Hardt]{miller2020strategic}
Miller, J., Milli, S., and Hardt, M.
\newblock Strategic classification is causal modeling in disguise.
\newblock In
  \emph{\href{https://proceedings.mlr.press/v119/miller20b.html}{International
  Conference on Machine Learning}}, volume 119, pp.\  6917--6926. PMLR, 2020.

\bibitem[Milli et~al.(2019)Milli, Miller, Dragan, and Hardt]{milli2019social}
Milli, S., Miller, J., Dragan, A.~D., and Hardt, M.
\newblock The social cost of strategic classification.
\newblock In \emph{\href{https://arxiv.org/abs/1808.08460}{Proceedings of the
  Conference on Fairness, Accountability, and Transparency}}, pp.\  230--239,
  2019.
\newblock \doi{10.1145/3287560.3287576}.

\bibitem[Rosenfeld \& Rosenfeld(2024)Rosenfeld and Rosenfeld]{rosenfeld2024one}
Rosenfeld, E. and Rosenfeld, N.
\newblock One-shot strategic classification under unknown costs.
\newblock In
  \emph{\href{https://proceedings.mlr.press/v235/rosenfeld24a.html}{International
  Conference on Machine Learning}}, volume 235, pp.\  42719--42741. PMLR, 2024.

\bibitem[Shao et~al.(2023)Shao, Blum, and Montasser]{shao2023strategic}
Shao, H., Blum, A., and Montasser, O.
\newblock Strategic classification under unknown personalized manipulation.
\newblock In
  \emph{\href{https://proceedings.neurips.cc/paper_files/paper/2023/hash/543924fdf260ba990f2ef84f940f3db2-Abstract.html}{Advances
  in Neural Information Processing Systems (NeurIPS)}}, volume~36, pp.\
  26452--26484, 2023.

\bibitem[Shavit et~al.(2020)Shavit, Edelman, and Axelrod]{shavit2020causal}
Shavit, Y., Edelman, B.~L., and Axelrod, B.
\newblock Causal strategic linear regression.
\newblock In
  \emph{\href{https://proceedings.mlr.press/v119/shavit20a.html}{International
  Conference on Machine Learning}}, volume 119, pp.\  8676--8686. PMLR, 2020.

\bibitem[Sion(1958)]{sion1958general}
Sion, M.
\newblock On general minimax theorems.
\newblock \emph{\href{https://doi.org/10.2140/pjm.1958.8.171}{Pacific Journal
  of Mathematics}}, 8\penalty0 (1):\penalty0 171--176, 1958.
\newblock \doi{10.2140/pjm.1958.8.171}.

\bibitem[Sundaram et~al.(2021)Sundaram, Vullikanti, Xu, and
  Yao]{sundaram2021pac}
Sundaram, R., Vullikanti, A., Xu, H., and Yao, F.
\newblock {PAC}-learning for strategic classification.
\newblock In
  \emph{\href{https://proceedings.mlr.press/v139/sundaram21a.html}{International
  Conference on Machine Learning}}, volume 139, pp.\  9978--9988. PMLR, 2021.

\bibitem[Trachtenberg \& Rosenfeld(2025)Trachtenberg and
  Rosenfeld]{trachtenberg2025strategic}
Trachtenberg, B. and Rosenfeld, N.
\newblock Strategic classification with non-linear classifiers.
\newblock In
  \emph{\href{https://proceedings.neurips.cc/paper_files/paper/2025/hash/c1d4798259250f2b4fe38614b48f8996-Abstract-Conference.html}{Advances
  in Neural Information Processing Systems (NeurIPS)}}, volume~38, pp.\
  133601--133633, 2025.

\bibitem[Vapnik(1991)]{vapnik1991principles}
Vapnik, V.
\newblock Principles of risk minimization for learning theory.
\newblock In
  \emph{\href{https://proceedings.neurips.cc/paper/1991/hash/ff4d5fbbafdf976cfdc032e3bde78de5-Abstract.html}{Advances
  in Neural Information Processing Systems}}, volume~4, 1991.

\bibitem[Vidros et~al.(2017)Vidros, Kolias, Kambourakis, and
  Akoglu]{vidros2017emscad}
Vidros, S., Kolias, C., Kambourakis, G., and Akoglu, L.
\newblock Automatic detection of online recruitment frauds: Characteristics,
  methods, and a public dataset.
\newblock \emph{\href{https://doi.org/10.3390/fi9010006}{Future Internet}},
  9\penalty0 (1):\penalty0 6, 2017.
\newblock \doi{10.3390/fi9010006}.

\bibitem[Wang et~al.(2024)Wang, Fu, Zou, and Jia]{wang2024mmcert}
Wang, Y., Fu, H., Zou, W., and Jia, J.
\newblock {MMCert}: Provable defense against adversarial attacks to multi-modal
  models.
\newblock In
  \emph{\href{https://openaccess.thecvf.com/content/CVPR2024/html/Wang_MMCert_Provable_Defense_against_Adversarial_Attacks_to_Multi-modal_Models_CVPR_2024_paper.html}{Proceedings
  of the IEEE/CVF Conference on Computer Vision and Pattern Recognition
  (CVPR)}}, pp.\  24655--24664, 2024.
\newblock \doi{10.1109/cvpr52733.2024.02328}.

\bibitem[Yang et~al.(2021)Yang, Lin, Barman, Condessa, and
  Kolter]{yang2021defending}
Yang, K., Lin, W.-Y., Barman, M., Condessa, F., and Kolter, Z.
\newblock Defending multimodal fusion models against single-source adversaries.
\newblock In
  \emph{\href{https://openaccess.thecvf.com/content/CVPR2021/html/Yang_Defending_Multimodal_Fusion_Models_Against_Single-Source_Adversaries_CVPR_2021_paper.html}{Proceedings
  of the IEEE/CVF Conference on Computer Vision and Pattern Recognition
  (CVPR)}}, pp.\  3340--3349, 2021.

\bibitem[Ye et~al.(2018)Ye, Qian, Chen, Wu, Zhou, De~Mars, Yang, and
  Zhang]{ye2018customized}
Ye, P., Qian, J., Chen, J., Wu, C.-h., Zhou, Y., De~Mars, S., Yang, F., and
  Zhang, L.
\newblock Customized regression model for {Airbnb} dynamic pricing.
\newblock In
  \emph{\href{https://www.kdd.org/kdd2018/accepted-papers/view/customized-regression-model-for-Airbnb-dynamic-pricing}{ACM
  SIGKDD International Conference on Knowledge Discovery \& Data Mining}}, pp.\
   932--940, 2018.
\newblock \doi{10.1145/3219819.3219830}.

\bibitem[Zhang \& Conitzer(2021)Zhang and Conitzer]{zhang2021incentive}
Zhang, H. and Conitzer, V.
\newblock Incentive-aware {PAC} learning.
\newblock In
  \emph{\href{https://cdn.aaai.org/ojs/16726/16726-13-20220-1-2-20210518.pdf}{Proceedings
  of the AAAI Conference on Artificial Intelligence}}, volume~35, pp.\
  5797--5804, 2021.
\newblock \doi{10.1609/aaai.v35i6.16726}.

\end{thebibliography}
\end{document}